\documentclass[twoside,10pt]{article}
\usepackage{todonotes}

\usepackage{titling}
\usepackage[letterpaper,margin=1.25in,headsep=21pt]{geometry}
\usepackage{amsmath,amsthm,amssymb,mathtools,mathrsfs,bm}
\usepackage[T1]{fontenc}
\usepackage{lmodern,microtype,xcolor,enumitem}
\usepackage[small,explicit]{titlesec}
\usepackage[small,labelfont=bf,labelsep=period]{caption}
\usepackage[pdfusetitle,linktocpage=true,colorlinks=true,
            linkcolor=purple,urlcolor=purple,citecolor=blue!80!black]{hyperref}
\usepackage[nameinlink,noabbrev,capitalize]{cleveref}

\title{\large\bfseries Constant-Cost Randomized Communication: Monochromatic Rectangles and Sign-Rank}

\author{\normalsize\scshape
    Yuting Fang\thanks{The Ohio State University,
    \texttt{\{fang.564,hatami.2\}@osu.edu}.}
    \and
    \normalsize\scshape Hamed Hatami\thanks{McGill University,
    \texttt{hatami@cs.mcgill.ca}.
    Supported by an NSERC grant.}
    \and
    \normalsize\scshape Pooya Hatami\texorpdfstring{\footnotemark[1]}{}
    \and
    \normalsize\scshape Kaave Hosseini\thanks{University of Rochester,
    \texttt{kaave.hosseini@rochester.edu}.}
}
\date{}

\newcommand{\shorttitle}{Constant-Cost Communication, Rectangles, and Sign-Rank}
\newcommand{\shortauthors}{Fang, H. Hatami, P. Hatami, and Hosseini}

\makeatletter 

\newcommand{\ps@bookheader}{%
  \let\@oddfoot\@empty
  \let\@evenfoot\@empty
  \def\@oddhead{\hfil{\small\MakeUppercase{\shortauthors}}\hfil\thepage}%
  \def\@evenhead{\thepage\hfil{\small\MakeUppercase{\shorttitle}}\hfil}%
}
\makeatother
\renewenvironment{abstract}
  {\quotation\noindent\small\textbf{\abstractname.}\enspace\ignorespaces}
  {\endquotation}
\titlelabel{\thetitle.\enspace}
\titleformat{\paragraph}[runin]
  {\normalfont\normalsize\bfseries}{\theparagraph}{1em}{#1}[.]
\titlespacing{\paragraph}{0pt}{1.5ex plus 1ex minus .2ex}{0.7em}

\newtheoremstyle{slbody}{8pt}{8pt}{\normalfont\slshape}{}{\bfseries}{.}{0.5em}
  {\thmname{#1}\thmnumber{ #2}\thmnote{ \normalfont(\textit{#3})}}
\theoremstyle{slbody}
\newtheorem{theorem}{Theorem}[section]
\newtheorem{lemma}[theorem]{Lemma}
\newtheorem{corollary}[theorem]{Corollary}
\newtheorem{proposition}[theorem]{Proposition}

\newcommand{\BPP}{\mathsf{BPP}}
\newcommand{\RP}{\mathsf{RP}}
\newcommand{\UPP}{\mathsf{UPP}}
\newcommand{\NP}{\mathsf{NP}}
\newcommand{\Pcc}{\mathsf{P}}
\newcommand{\EQ}{\mathsf{EQ}}
\newcommand{\D}{\mathsf{D}}
\newcommand{\R}{\mathsf{R}}

\DeclareMathOperator{\sr}{rk_\pm}
\DeclareMathOperator{\rect}{rect}
\DeclareMathOperator{\rk}{rank}
\DeclareMathOperator{\tr}{tr}

\newcommand{\F}{\mathbb F}
\newcommand{\E}{\mathbb E}
\newcommand{\ind}{\mathbf 1}
\newcommand{\zero}{\mathbf 0}

\newcommand{\fnorm}[1]{\lVert\widehat{#1}\rVert_1}

\newcommand{\eps}{\varepsilon}

\begin{document}
\maketitle\thispagestyle{empty}
 
\begin{abstract}
We construct an $n$-bit {\sc xor} communication problem with constant
randomized communication complexity whose maximum monochromatic
rectangle density is nevertheless very small,
$2^{-\Omega(n^{1/4})}$, and whose sign-rank is very high,
$\Omega(n/\log n)$, nearly matching an $O(n)$ upper bound. Our
construction builds on the rank-one problem of Sherstov and
Storozhenko~\cite{SS24}. 

Our results give strong quantitative answers to several open
questions. In particular, constant-cost randomized protocols
cannot be simulated by polylogarithmic-cost deterministic protocols
with one-sided-error or nondeterministic oracles, nor by
constant-cost unbounded-error protocols:
\[
    \BPP_0^{\mathsf{cc}} \nsubseteq \Pcc^{\RP\mathsf{cc}}, \quad
    \BPP_0^{\mathsf{cc}} \nsubseteq \Pcc^{\NP\mathsf{cc}}, \quad\text{and}\quad
    \BPP_0^{\mathsf{cc}} \nsubseteq \UPP_0^{\mathsf{cc}}.
\]

The proof was first found by an AI model and then reworked by the
authors.
\end{abstract}

\medskip
\baselineskip=13.5pt

\section{Introduction}\label{sec:intro}
Randomized communication is substantially more powerful than
deterministic communication. For example, the $n$-bit
Equality function requires $n+1$ bits of deterministic communication but only $O(1)$ bits with shared randomness. Yet beyond this
elementary example, remarkably few problems with constant randomized
communication complexity (the class $\BPP^{\mathsf{cc}}_0$) are known. This scarcity has led
to several questions in the literature about whether problems with small
randomized communication complexity are highly structured. For example, must
they have large monochromatic rectangles, small sign-rank, or admit efficient
deterministic protocols with \emph{one-sided-error} oracles?

We answer these questions in the negative by constructing an $n$-bit
problem in $\BPP^{\mathsf{cc}}_0$ with no large monochromatic rectangles and with sign-rank
$\Omega(n/\log n)$. 

For a
Boolean matrix $F$, let $\R(F)$ denote
its \emph{randomized communication complexity}, defined as the minimum
cost of a randomized protocol with shared randomness (public coins) that computes $F$ with
two-sided error at most $1/3$ on every input. Let $\rect(F)$ denote the
largest density of a monochromatic rectangle of $F$, and let $\sr(F)$
denote its \emph{sign-rank}, the minimum rank of a real matrix obtained
by replacing each $0$-entry of $F$ with a positive number and each $1$-entry with a
negative number. 

\begin{theorem}\label{thm:main}
For every sufficiently large $n$, there exists a set
$A \subseteq\F_2^n$ such that the $\F_2^n\times\F_2^n$ Boolean matrix
$F_n(x,y)\coloneqq\ind_{A}(x+y)$ satisfies $\R(F_n)\le 25$,
\[
  \rect(F_n)\le 2^{-\Omega(n^{1/4})}
  \qquad\text{and}\qquad
  \sr(F_n)=\Omega\!\left(\frac{n}{\log n}\right).
\]
\end{theorem} 

\cref{thm:main} gives a strong negative answer to a question of Chattopadhyay, Lovett, and Vinyals~\cite[Problem~6.1]{CLV19}, who asked
whether $\rect(F)\ge 2^{-O(\R(F))}$ for every Boolean matrix $F$. Below we
discuss three main consequences of \cref{thm:main}.

\paragraph{Two-sided error and one-sided oracles} First, 
 \cref{thm:main} shows that two-sided error cannot be simulated by
combining one-sided-error protocols. Let $\D^{\RP}(F)$ denote the
minimum cost of a deterministic protocol for $F$ with adaptive oracle
access to one-sided-error protocols.  Since a one-sided protocol of cost $h$ forces a monochromatic
rectangle of density $2^{-O(h)}$~\cite{HHH23}, we have the following lower bound.

\begin{corollary}\label[corollary]{cor:separations}
The matrices in \cref{thm:main} satisfy $\D^{\RP}(F_n)=\Omega(n^{1/4})$.
\end{corollary} 

\paragraph{Margin and sign-rank}
Second, \cref{thm:main} answers a question of Linial, Mendelson,
Schechtman, and Shraibman~\cite{LMSS07} on margin versus sign-rank. The
\emph{margin} of a Boolean matrix is the largest $\gamma>0$ for which
its rows and columns can be realized by unit vectors in a Euclidean
space whose inner products are at least $\gamma$ on the $0$-entries and
at most $-\gamma$ on the $1$-entries. Having constant margin is equivalent to belonging to
$\BPP_0^{\mathsf{cc}}$~\cite{LS09a,HHP+22}.

Linial et al.~\cite{LMSS07} proved that every $N\times N$ matrix of
margin $\gamma$ has sign-rank $O(\gamma^{-2}\log N)$, and asked whether
the dependence on $N$ is necessary. \cref{thm:main} answers this in the
affirmative and shows that the $\log N$ factor is nearly tight: our
$2^n\times 2^n$ matrices have constant margin yet sign-rank
$\Omega(n/\log n)$.

\paragraph{The $\gamma_2$ norm and approximate $\gamma_2$ norm}  Balla,
Hambardzumyan, and Tomon~\cite{BHT26} proved that every Boolean matrix
of bounded $\gamma_2$ norm contains a monochromatic rectangle of
constant density. More recently, Beke et al.~\cite{BGHJN26} established a complete characterization of such matrices as precisely those computable by
constant-cost deterministic protocols with access to an equality
oracle:  $\D^{\EQ}(F)\le 2^{O(\|F\|_{\gamma_2}^4)}$ for
every Boolean matrix $F$. 

In contrast, our result shows that even the existence of a large
monochromatic rectangle fails for the \emph{approximate} $\gamma_2$ norm: 
 for every fixed $0<\varepsilon<1/2$, bounded
$\varepsilon$-approximate $\gamma_2$ norm is equivalent to belonging to $\BPP_0^{\mathsf{cc}}$~\cite[Section~3.3]{HHP+22}, so the
matrices $F_n$ in \cref{thm:main} have bounded approximate $\gamma_2$
norm yet $\rect(F_n)\le 2^{-\Omega(n^{1/4})}$. 

\subsection{Related work}
Chattopadhyay, Lovett, and Vinyals~\cite{CLV19} showed that
$\BPP^{\mathsf{cc}} \not\subseteq \Pcc^{\EQ}$, and subsequent work obtained similar
separations in the constant-cost regime~\cite{HHH23,HWZ22,FGHH25}. A
stronger question was whether $\BPP^{\mathsf{cc}}\subseteq\Pcc^{\NP{\mathsf{cc}}}$. Since every
problem in $\Pcc^{\NP{\mathsf{cc}}}$ has a monochromatic rectangle of density
$2^{-\operatorname{polylog} n}$~\cite{IW10}, G\"o\"os, Kamath, Pitassi,
and Watson~\cite{GKPW17} asked whether the same holds for $\BPP^{\mathsf{cc}}$,
and Chattopadhyay et al.~\cite[Problem~6.1]{CLV19} asked whether
$\rect(F)\ge 2^{-O(\R(F))}$. Wang and Wu~\cite{WWlog} refuted both with
a function of randomized cost $\Theta(\log n)$ and
$\rect(F)\le 2^{-\Omega(n)}$, leaving the constant-cost setting
open~\cite[Question~8]{HH24}. In a recent AI-assisted preliminary preprint~\cite{WWconstant}, they report constant-cost separations with
$\rect(F)=2^{-\Theta(n^{1/10})}$ and $\sr(F)=\Omega(n^{3/5})$.  

Turning to margin versus sign-rank, Hatami, Hosseini, and
Meng~\cite{HHM23} obtained a separation for partial functions. For
total functions, testing fixed Hamming distance was a natural
candidate~\cite{LMSS07,HHP+22,HH24}, until G\"o\"os, Harms, Imbach, and
Sokolov~\cite{GHIS25} proved that its sign-rank is bounded. This left
the matrix-rank problem of Sherstov and Storozhenko~\cite{SS24}
(deciding whether the sum of two binary matrices has rank at most one)
as the main remaining candidate~\cite{GHIS26}. However, that problem
admits a constant-cost one-sided-error protocol and contains a large
$0$-rectangle. Our construction builds on this problem by incorporating
shifts from a random linear subspace to eliminate all large
monochromatic rectangles.

\paragraph{AI methodology}
With the release of Astra 6.3, prompts by different
authors of this paper produced several constructions over
$\F_{2^k}$. After directing the AI to the rank-one problem of~\cite{SS24}, it found examples similar to the one presented here.
The final construction and its proof were then simplified through many
further interactions with the AI.

\section{The construction and the protocol}\label{sec:construction}

We start with the rank-one projection test of Sherstov and
Storozhenko~\cite{SS24}.

\begin{proposition}[{\cite[Section~3.7]{SS24}}]\label[proposition]{prop:ranktest}
For any positive integers $m,\ell$, there is a $25$-bit public-coin
protocol that, given matrices $X,Y\in\F_2^{m\times\ell}$, always
accepts when $\rk(X+Y)\le1$ and accepts with probability at most $3/16$
when $\rk(X+Y)\ge2$.
\end{proposition}

The protocol simply samples uniform matrices $L\in\F_2^{5\times m}$
and $R\in\F_2^{\ell\times 5}$ using shared randomness; Alice sends the
$5\times 5$ matrix $LXR$, and Bob accepts if
$\rk\big(L(X+Y)R\big)\le 1$.

The rank-one problem has large $0$-rectangles. For instance, fixing the upper-left $2\times 2$ submatrix of Alice's input to
zero and Bob's to the identity forces the sum to have rank at least two
regardless of the remaining entries. Thus, the problem contains a $0$-rectangle of density $2^{-8}$.

To get around this, we allow shifts from a subspace $\mathcal H$
known to both players. We ask whether
\[
    \rk(X+Y+H)\le 1 \qquad\text{for some }H\in\mathcal H.
\]
 
\paragraph{The communication problem} Let $r$ be a sufficiently large multiple of $32$. Partition each matrix in $\mathcal M\coloneqq\F_2^{r^2\times r^2}$ into $r$ consecutive row blocks of size $r\times r^2$. For  $X\in\mathcal M$, write $X_i$ for its $i$th block.

Fix a subspace $\mathcal H\le\mathcal M$, known to both players. Let $\mathcal W_i\coloneqq\{H_i:H\in\mathcal H\}$ and define
\[
 \mathcal W\coloneqq\mathcal W_1\times\cdots\times\mathcal W_r,\qquad
 A\coloneqq\mathcal H+\{W\in\mathcal W:\rk W\le1\}.
\]
Alice receives $X\in\mathcal W$ and Bob receives $Y\in\mathcal W$. They wish to compute
\[
 F_A(X,Y)\coloneqq\ind_A(X+Y).
\]
Thus $F_A(X,Y)=1$ if and only if $\rk(X+Y+H)\le 1$ for some
$H\in\mathcal H$. We will choose $\mathcal H$ so that, for every
$i\in[r]$, the block projection $\pi_i:\mathcal H\to\mathcal W_i$ given by
$H\mapsto H_i$ is \emph{bijective} and $\mathcal W_i$ has codimension $6r$
in $\F_2^{r\times r^2}$. In particular, $\dim\mathcal H=\Theta(r^3)$
and $\dim\mathcal W=\Theta(r^4)$.

\begin{lemma}[The randomized protocol]\label[lemma]{lem:protocol}
If each block projection $\pi_i:\mathcal H\to\mathcal W_i$ is bijective and
every $W\in\mathcal W$ with $\rk W\le1$ has fewer than $r/4$ nonzero blocks,
then $\R(F_A)\le25$.
\end{lemma} 
\begin{proof}
Given inputs $X,Y\in\mathcal W$, the players use shared randomness to sample a uniform index $i\in[r]$ and run the protocol of \cref{prop:ranktest} on $X+\pi_i^{-1}(X_i)$ and $Y+\pi_i^{-1}(Y_i)$.  By linearity their sum is
\[
 X+Y+\pi_i^{-1}(X_i+Y_i).
\]
If $X+Y=H+W$ with $H\in\mathcal H$ and $W\in\mathcal W$ satisfying $\rk W\le1$, then $W$ has fewer than $r/4$ nonzero blocks, so $W_i=\zero$ with probability greater than $3/4$. Whenever this holds, $\pi_i^{-1}(X_i+Y_i)=H$ and the protocol always accepts. If $X+Y\notin A$, every shifted sum $X+Y+H$ has rank at least two, so the acceptance probability is at most $3/16$.
\end{proof}
\paragraph{Sparsity for a random subspace}
Let $V$ be a vector space over $\F_2$ of dimension $r^3-6r$. Throughout the rest of the paper, we take $\mathcal H$ to be the
image of a uniformly random linear map
\[
 L:V\to\mathcal M.
\]
Write $L_i(c)\coloneqq (L(c))_i$ for the $i$th row block of $L(c)$.
The maps $L_1,\ldots,L_r$ are independent uniform linear maps
from $V$ to $\F_2^{r\times r^2}$, and $\mathcal W_i$ is the
image of $L_i$.

\begin{lemma}\label[lemma]{lem:sparse}
With probability $1-o(1)$ over $\mathcal H$, each $\mathcal W_i$ has codimension $6r$, every projection
$\pi_i:\mathcal H\to\mathcal W_i$ is bijective, and every $W\in\mathcal W$ with
$\rk W\le1$ has fewer than $r/4$ nonzero blocks.
\end{lemma}
\begin{proof}
If every $L_i$ is injective, then each $\mathcal W_i$ has codimension $6r$, $L$ is injective, and each projection
$\pi_i:\mathcal H\to\mathcal W_i$ is bijective. 
For fixed $i\in[r]$ and nonzero $c\in V$, the block $L_i(c)$
is uniform in $\F_2^{r\times r^2}$ and hence equals $\zero$
with probability $2^{-r^3}$. A union bound over $i$ and $c$ gives
\[
 \Pr[\text{some }L_i\text{ is not injective}]\le r|V|2^{-r^3}=r2^{-6r}=o(1).
\]

A rank-one matrix has the form $uv^\top$ with $u,v\ne\zero$.
Fix a nonzero $v\in\F_2^{r^2}$ and a block $i\in[r]$.
The block space $\mathcal W_i$ contains $sv^\top$ for some
nonzero $s\in\F_2^r$ precisely when $L_i(c)=sv^\top$ for some
such $s$ and some nonzero $c\in V$. A union bound over
$s$ and $c$ gives a probability of at most
\[
 (2^r-1)(|V|-1)\,2^{-r^3}\le 2^{-5r}.
\]
Since the subspaces $\mathcal W_i$ are independent, a union bound over
$v$ and over all choices of $r/4$ blocks bounds the
probability that the third conclusion fails by
\[
 2^{r^2}\binom r{r/4}(2^{-5r})^{r/4}\le 2^{-r^2/4+r}=o(1).\qedhere
\]
\end{proof}

\section{Proof of the main theorem}
All averages on finite sets are uniform unless specified otherwise.
For  a finite-dimensional vector space
$G$ over $\F_2$ and a function $g:G\to\mathbb R$, write
\[
 \widehat g(\chi)\coloneqq\E_{z\in G}g(z)\chi(z),\qquad
 \fnorm{g}\coloneqq\sum_\chi|\widehat g(\chi)|,
\]
where $\chi$ ranges over the characters of $G$.

Our proof of \cref{thm:main} relies on the following main Fourier estimate for the set $A$ defined in \cref{sec:construction}. We defer its proof to \cref{sec:fourier}.
 
\begin{proposition}[Main Fourier estimate]\label[proposition]{prop:fourier}
There are absolute constants $C,c>0$ such that, with probability $1-o(1)$
over $\mathcal H$, every $g:\mathcal W\to\mathbb R$ with $\fnorm{g}\le1$
satisfies 
\[
 |\E g|\le C\|g\|_{L^\infty(A)}^{c}+2^{-cr}.
\]
\end{proposition} 

\subsection{Monochromatic rectangles}
We first record a simple criterion for bounding the size of $0$-rectangles in an XOR matrix.

\begin{lemma}\label[lemma]{lem:rect}
Let $A\subseteq G$ and $F_A(x,y)\coloneqq\ind_A(x+y)$. Suppose every $g:G\to\mathbb R$ vanishing on $A$ satisfies $|\E g|\le\eps\fnorm{g}$. Then every $0$-rectangle of $F_A$ has density at most $\eps^2$.
\end{lemma}
\begin{proof}
Let $S\times T$ be a $0$-rectangle of density $\rho$, and consider the convolution
\[
 g(z)\coloneqq(\ind_S*\ind_T)(z)=\E_{x\in G}\ind_S(x)\ind_T(x+z).
\]
Since $(S+T)\cap A=\varnothing$, the function $g$ vanishes on $A$. We have $\E g=\rho$, and $\widehat g(\chi)=\widehat{\ind_S}(\chi)\widehat{\ind_T}(\chi)$ for every character $\chi$ of $G$. By Cauchy--Schwarz and Parseval,
\[
 \fnorm{g}=\sum_\chi|\widehat{\ind_S}(\chi)|\,|\widehat{\ind_T}(\chi)|
 \le\left(\sum_\chi|\widehat{\ind_S}(\chi)|^2\right)^{1/2}
 \left(\sum_\chi|\widehat{\ind_T}(\chi)|^2\right)^{1/2}=\sqrt\rho.
\]
Applying the hypothesis to $g$ gives $\rho\le\eps\sqrt\rho$, and hence $\rho\le\eps^2$.
\end{proof}

\begin{proposition}\label[proposition]{prop:rect}
With probability $1-o(1)$ over $\mathcal H$, we have
$\rect(F_A)\le 2^{-\Omega(r)}$.
\end{proposition}

\begin{proof}
By a union bound, the conclusions of \cref{lem:sparse} and
\cref{prop:fourier} hold simultaneously with probability $1-o(1)$.
Fix such a subspace $\mathcal H$.

Every matrix of rank at most one in $\mathcal M$ has the form
$uv^\top$ with $u\in\F_2^{r^2}$ and $v\in\F_2^{r^2}$, so there are at most $2^{2r^2}$
such matrices. Together with the $2^{\dim\mathcal H}$ choices of shift
$H\in\mathcal H$, this yields $|A|\le 2^{\dim\mathcal H+2r^2}$.
Since $\E F_A=|A|/|\mathcal W|$, every $1$-rectangle has density at most
\begin{equation}\label{eq:ones}
 \frac{|A|}{|\mathcal W|}
 \le 2^{\dim\mathcal H+2r^2-\dim\mathcal W}=2^{-\Omega(r^4)}.
\end{equation}

For $0$-rectangles, consider any nonzero $g:\mathcal W\to\mathbb R$
vanishing on $A$. Applying \cref{prop:fourier} to $g/\fnorm{g}$ yields
\[
 |\E g|\le 2^{-\Omega(r)}\fnorm{g}.
\]
By \cref{lem:rect}, every $0$-rectangle of $F_A$ has density at most
$2^{-\Omega(r)}$. Together with \eqref{eq:ones}, this gives
$\rect(F_A)\le 2^{-\Omega(r)}$.
\end{proof}
\subsection{Sign-rank}
By Alon et al.~\cite[Theorem~1.3]{APP+05}, a matrix of sign-rank $d$
contains a monochromatic rectangle of density at least $2^{-2d-2}$.
Therefore, our rectangle bound already gives an $\Omega(n^{1/4})$
lower bound on sign-rank. To obtain the promised stronger bound, we
use the sparsity of the $1$-entries, as in the one-sided Forster
criterion of Hart and Hosseini~\cite{HartHosseini26}. For XOR
functions, we give a short direct proof using a volume argument. 

\begin{lemma}\label[lemma]{lem:sr}
Let $G$ be a finite binary vector space, $A\subseteq G$, $\delta\coloneqq|A|/|G|$, and $d\coloneqq\sr(F_A)$, where $F_A(x,y)\coloneqq\ind_A(x+y)$. There exists a function $g:G\to\mathbb R$ satisfying
\[
 \fnorm{g}\le1,\qquad |\E g|\ge\frac1d-2\delta,\qquad
 \|g\|_{L^\infty(A)}\le3\delta^{1/d}.
\]
\end{lemma}
\begin{proof}
By Forster's normalization~\cite{Forster02}, there exist unit vectors
$u_x,v_y\in\mathbb R^d$ with $\E_x u_xu_x^\top=I_d/d$ such that
$M_{x,y}\coloneqq\langle u_x,v_y\rangle$ is positive when $x+y\in A$ and
negative otherwise. Define $g(z)\coloneqq\E_x M_{x,x+z}$. Then 
$\widehat g(\chi)=\langle\widehat u(\chi),\widehat v(\chi)\rangle$ for
every character $\chi$ of $G$, so Cauchy--Schwarz and Parseval give
\[
 \fnorm{g}\le\left(\sum_\chi\|\widehat u(\chi)\|_2^2\right)^{1/2}
 \left(\sum_\chi\|\widehat v(\chi)\|_2^2\right)^{1/2}=1.
\]
Moreover, since $|M_{x,y}|\le1$ and
$\E_{x,y}M_{x,y}^2=\E_y\|v_y\|_2^2/d=1/d$, we have
\[
 -\E g=\E_{x,y}\big(|M_{x,y}|-2\max\{M_{x,y},0\}\big)
 \ge \E_{x,y}M_{x,y}^2-2\delta=\frac1d-2\delta.
\]

Now fix $z\in A$. For each $x\in G$, set $t_x\coloneqq M_{x,x+z}\in(0,1]$
and let $\mathcal B_x\subseteq\mathbb R^d$ be the open ball of radius
$t_x/2$ centered at $u_x$. We claim that every point of $\mathbb R^d$
belongs to at most $|A|$ of these balls. Indeed, take any point in their
union and choose a ball $\mathcal B_x$ of largest radius containing it.
For every $\mathcal B_{x'}$ containing the same point, the triangle
inequality gives
\[
 \|u_x-u_{x'}\|_2<\frac{t_x+t_{x'}}2\le t_x,
\]
and hence $M_{x',x+z}=\langle u_{x'},v_{x+z}\rangle\ge t_x-\|u_x-u_{x'}\|_2>0$.
Since column $x+z$ of $M$ has exactly $|A|$ positive entries, at most
$|A|$ such indices $x'$ exist.

Every ball $\mathcal B_x$ lies in the ball of radius $3/2$ centered at
the origin. Comparing volumes therefore gives
\[
 \sum_{x\in G}(t_x/2)^d\le |A|(3/2)^d,
\]
or equivalently $\E_x t_x^d\le 3^d\delta$. By Jensen's inequality,
\[
 0<g(z)=\E_x t_x\le\big(\E_x t_x^d\big)^{1/d}\le 3\delta^{1/d}.\qedhere
\]
\end{proof}

\begin{proposition}\label[proposition]{prop:sr}
With probability $1-o(1)$ over $\mathcal H$, we have
\[
 \sr(F_A)=\Omega(r^4/\log r).
\]
\end{proposition}
\begin{proof}
By a union bound, the conclusions of \cref{lem:sparse} and
\cref{prop:fourier} hold simultaneously with probability $1-o(1)$.
Fix such a subspace $\mathcal H$.

Write $n\coloneqq\dim\mathcal W=\Theta(r^4)$, $d\coloneqq\sr(F_A)$, and
$\delta\coloneqq |A|/|\mathcal W|$.
By \eqref{eq:ones}, we have $\delta\le 2^{-\Omega(n)}$.
Applying \cref{prop:fourier} to the function $g$ given by
\cref{lem:sr}, we obtain
\[
 \frac1d-2\delta
 \le |\E g|
 \le O\left(2^{-\Omega(n/d)}\right)+2^{-\Omega(r)}.
\]
We may assume $d\le n$, since otherwise we are done.
As $r=\Theta(n^{1/4})$, both $2\delta$ and the second
error term are $o(1/d)$. It follows that
\[
 \frac1d\le O\left(2^{-\Omega(n/d)}\right),
\]
and hence $n/d=O(\log n)$, as desired.
\end{proof}

\subsection{Putting things together}
We now combine the preceding bounds to prove \cref{thm:main}.

\begin{proof}[Proof of \cref{thm:main}]
For any sufficiently large $n$, let $r$ be the largest multiple of $32$
with $r^4\le n$, so that $r^4=\Theta(n)$ and $r=\Theta(n^{1/4})$. 
By a union bound, the conclusions of \cref{lem:sparse,prop:rect,prop:sr}
hold simultaneously with probability $1-o(1)$ over $\mathcal H$.
Fix such a subspace $\mathcal H$. By \cref{lem:protocol,prop:rect,prop:sr},
we have
\[
 \R(F_A)\le25,\qquad
 \rect(F_A)\le2^{-\Omega(n^{1/4})},\qquad
 \sr(F_A)=\Omega(n/\log n).
\]
Identifying $\mathcal W$ with $\F_2^{\dim\mathcal W}$ and replacing $A$ by
$A\times\F_2^{n-\dim\mathcal W}$ merely duplicates rows and columns,
preserving all three quantities.
\end{proof}
\section{Proof of the main Fourier estimate}\label{sec:fourier}

For matrices of the same size over $\F_2$, let
$B\cdot X\coloneqq\tr(BX^\top)\in\F_2$ denote their entrywise dot
product. For a matrix subspace $V$, write $V^\perp$ for its
orthogonal complement under this product.
For $B\in\mathcal M$, write $\chi_B(X)\coloneqq(-1)^{B\cdot X}$.
Every character of $\mathcal W$ is the restriction of some $\chi_B$.

Two  matrices $B,B'\in\mathcal M$ represent the same character of
$\mathcal W$ if and only if $B_i+B'_i\in\mathcal W_i^\perp$ for
every $i\in[r]$. We may therefore fix for each character a
\emph{blockwise minimum-rank} representative $B$, meaning that
\[
 \rk B_i=\min_{T\in\mathcal W_i^\perp}\rk(B_i+T)
 \qquad\text{for every }i\in[r].
\]
In particular, the trivial character is represented by $\zero$.

For $J\subseteq[r]$, let $B_J$ denote the restriction of $B$ to
the row blocks indexed by $J$.

\subsection{Averaging over the blocks}

For independent uniform $u\in\F_2^{r^2}$ and $v\in\F_2^{r^2}$, we have
\[
 \E_{u,v}\chi_B(uv^\top)
 =\E_{u,v}(-1)^{u^\top Bv}
 =\Pr_v[Bv=\zero]
 =2^{-\rk B}.
\]
Thus averaging over random outer products makes the contribution
of a character exponentially small in the rank of its representative.
We use two properties of the random subspace $\mathcal H$.
The first ensures that every nontrivial character surviving the
average over shifts has high rank.

\begin{lemma}[High rank]\label[lemma]{lem:high-rank}
With probability $1-o(1)$ over $\mathcal H$, every nonzero
$B\in\mathcal M$ orthogonal to $\mathcal H$ satisfies $\rk B>r/32$.
\end{lemma}
\begin{proof}
For fixed nonzero $B\in\mathcal M$, the map $c\mapsto B\cdot L(c)$
is a uniform linear functional on $V$. Thus $B$ is orthogonal
to $\mathcal H$ with probability $2^{-\dim V}$. Since every matrix in
$\mathcal M$ of rank at most
$r/32$ is a sum of $r/32$ outer products, there are at most $2^{r^3/16}$ such
matrices. By a union bound, the failure probability is at most
$2^{r^3/16-\dim V}=o(1)$.
\end{proof}

The difficulty is that a random outer product need not belong to
$\mathcal W$. On a small set of blocks, we can sample matrices
inside $\mathcal W$ while approximately preserving the average
of every character.

\begin{lemma}[Comparison lemma]\label[lemma]{lem:local}
With probability $1-o(1)$ over $\mathcal H$, for every
$J\subseteq[r]$ of size at most $r/32$, there is a distribution
$\mathcal D_J$ supported on matrices in $\mathcal W$ of rank
at most one such that every blockwise minimum-rank
representative $B$ satisfies
\[
 \left|\E_{X\sim\mathcal D_J}\chi_B(X)
       -2^{-\rk B_J}\right|\le 2^{-r/32}.
\]
\end{lemma}

We defer the proof of \cref{lem:local} to \cref{sec:comparison}.
To pass from a few blocks to all blocks, we use the following
consequence of the polynomial approximation theorem of Huang and Viola.
\begin{lemma}[Rank approximation via AND]\label[lemma]{lem:and}
There is an absolute constant $c>0$ such that for every
integer $1\le t\le cr$, there are real coefficients $b_J$ satisfying
$\sum_{|J|\le r/32}|b_J|\le 2^{O(t)}$ such that for every $B\in\mathcal M$,
\[
 \left|2^{-\rk B}-\sum_{|J|\le r/32}b_J\,2^{-\rk B_J}\right|\le 2^{-t}.
\]
\end{lemma}

\begin{proof}
By Huang and Viola~\cite[Corollary~1.10]{HV22}, for every
integer $\sqrt{rt}\le d\le r$, there is a polynomial of degree
$O(d)$ and weight $2^{O(rt/d)}$ approximating $\mathrm{AND}_r$
within $2^{-t}$. Taking $d$ to be a sufficiently small constant
multiple of $r$ and then choosing $c$ sufficiently small gives
such an approximation of the form
\[
 P(x)=\sum_{|J|\le r/32}b_J\prod_{i\in J}x_i,
 \qquad \sum_{|J|\le r/32}|b_J|\le 2^{O(t)}.
\]
Fix $B\in\mathcal M$ and set $x_i=\ind\{B_iv=\zero\}$ for a
uniform $v\in\F_2^{r^2}$. Then
\[
 \E_v\mathrm{AND}_r(x)=\Pr_v[Bv=\zero]=2^{-\rk B},
 \qquad
 \E_v\prod_{i\in J}x_i=\Pr_v[B_Jv=\zero]=2^{-\rk B_J}.
\]
Averaging the approximation over $v$ proves the claim.
\end{proof}

\begin{proof}[Proof of \cref{prop:fourier}]
Fix a subspace $\mathcal H$ satisfying the conclusions of
\cref{lem:high-rank,lem:local}. Let $g:\mathcal W\to\mathbb R$
satisfy $\fnorm{g}\le1$.
Averaging $g$ over shifts in $\mathcal H$ keeps precisely the
Fourier terms whose characters are trivial on $\mathcal H$.
This preserves the mean and cannot increase the Fourier norm.
Since $A+\mathcal H=A$, averaging cannot increase $\|g\|_{L^\infty(A)}$. We may therefore assume that
\[
 g(X)=\sum_{B\perp\mathcal H}\widehat g(B)\chi_B(X),
\]
where we index the characters by their chosen representatives.
By \cref{lem:high-rank}, every nonzero $B$ in the sum has rank
greater than $r/32$.

By \cref{lem:and,lem:local}, for every $B$ in the sum,
\[
 \left|2^{-\rk B}
 -\sum_{|J|\le r/32}b_J\,\E_{X\sim\mathcal D_J}\chi_B(X)\right|
 \le 2^{-t}+2^{-r/32}\sum_{|J|\le r/32}|b_J|.
\]
Summing with coefficients $\widehat g(B)$ and using
$\fnorm{g}\le1$, $\widehat g(\zero)=\E g$, and the rank bound
for nonzero $B$, we obtain
\[
 \left|\E g-\sum_{|J|\le r/32}b_J\,\E_{X\sim\mathcal D_J}g(X)\right|
 \le 2^{-r/32}+2^{-t}+2^{-r/32}\sum_{|J|\le r/32}|b_J|.
\]
Each $\mathcal D_J$ is supported on matrices of rank at most one
in $\mathcal W$, all of which belong to $A$. Hence
\[
 |\E g|\le 2^{-r/32}+2^{-t}+2^{O(t)}(\|g\|_{L^\infty(A)}+2^{-r/32}).
\]
We may assume $\|g\|_{L^\infty(A)}+2^{-r/32}$ is sufficiently small, since otherwise
the result is trivial. Taking $t$ to be a sufficiently small constant
multiple of $\log_2(1/(\|g\|_{L^\infty(A)}+2^{-r/32}))$, rounded down, gives
\[
 |\E g|\le O\left(\|g\|_{L^\infty(A)}^{\Omega(1)}\right)+2^{-\Omega(r)}.
 \qedhere
\]
\end{proof}
\subsection{Proof of the comparison lemma}\label{sec:comparison}

We first establish a property of random matrices that will
be used twice in the proof of \cref{lem:local}.

\begin{lemma}\label[lemma]{lem:generators}
Let $M_{i,j}\in\F_2^{r\times r^2}$, for $i\in[r]$ and
$j\in[6r]$, be independent uniform matrices.
With probability $1-o(1)$, the following holds simultaneously
for every $J\subseteq[r]$ of size at most $r/32$.
For any family of vectors $z_{i,j}\in\F_2^r$, satisfying
\[
 \dim\operatorname{span}\{z_{i,j}:j\in[6r]\}\le3
 \qquad\text{for every }i\in J,
\]
we have
\[
 \sum_{i\in J}\sum_{j=1}^{6r}M_{i,j}^\top z_{i,j}=\zero
 \quad\Longrightarrow\quad
 z_{i,j}=\zero\text{ for all }i,j.
\]
\end{lemma}

\begin{proof}
For any fixed nonzero family of vectors $z_{i,j}$, the sum
is uniform in $\F_2^{r^2}$ and hence vanishes with
probability $2^{-r^2}$.

For each $i\in J$, there are at most $2^{3r}$ choices of
three vectors spanning a space containing all the $z_{i,j}$,
and at most $2^{18r}$ choices of the $6r$ vectors in their
span. A union bound over $J$ and all such families bounds
the failure probability by
\[
 2^r(2^{3r}2^{18r})^{r/32}2^{-r^2}
 \le 2^{r-11r^2/32}=o(1).\qedhere
\]
\end{proof}

\begin{proof}[Proof of \cref{lem:local}]
Condition on every $L_i$ being injective, so that the spaces
$\mathcal W_i^\perp$ are independent uniform $6r$-dimensional
subspaces of $\F_2^{r\times r^2}$. We may generate each
of these spaces by taking the span of $6r$ independent
uniform matrices $M_{i,1},\ldots,M_{i,6r}$ conditioned on
linear independence. Since both injectivity and linear
independence hold with probability $1-o(1)$, we may assume
that the conclusion of \cref{lem:generators} holds.

In particular, every nonzero matrix in each $\mathcal W_i^\perp$ has
rank $r$. Indeed, if a nonempty sum $M$ of the generators in block $i$
satisfies $M^\top z=\zero$ for some nonzero $z\in\F_2^r$, then
applying \cref{lem:generators} with $J=\{i\}$ and
$z_{i,j}\in\{\zero,z\}$ gives a contradiction.

For $J\subseteq[r]$, write $(\F_2^r)^J$ for the space of
vectors $u=(u_i)_{i\in J}$ with $u_i\in\F_2^r$.
We identify this space with the subspace of $\F_2^{r^2}$
obtained by setting $u_i=\zero$ for every $i\notin J$.

We take $\mathcal D_J$ to be the distribution of $uv^\top$
obtained by choosing $u\in(\F_2^r)^J$ uniformly and then
choosing $v\in\F_2^{r^2}$ uniformly subject to
$uv^\top\in\mathcal W$.

\paragraph{Witnesses}
Fix $J\subseteq[r]$ with $|J|\le r/32$ and a blockwise
minimum-rank representative $B$. The condition
$uv^\top\in\mathcal W$ is equivalent to $v$ being
orthogonal to the subspace
$\{T^\top u:T\in\mathcal W^\perp\}$. Consequently,
\begin{align*}
 \E_{X\sim\mathcal D_J}\chi_B(X)
 &=\Pr_u[B^\top u=T^\top u
     \text{ for some }T\in\mathcal W^\perp]\\
 &\ge\Pr_u[B^\top u=\zero]
 =2^{-\rk B_J},
\end{align*}
where the inequality follows by taking $T=\zero$.
Thus the difference between the two quantities is exactly
\[
 \Pr_u[\zero\ne B^\top u=T^\top u
     \text{ for some }T\in\mathcal W^\perp].
\]
Let $E$ be the set of $u$ in this event satisfying
$u_i\ne\zero$ for every $i\in J$. Since the probability
that some block in $J$ is zero is at most
$\frac r{32}2^{-r}$, it suffices to bound the density of $E$.

For each $u\in E$, fix a nonzero \emph{witness}
$T(u)\in\mathcal W^\perp$ satisfying
\[
 B^\top u=T(u)^\top u.
\]
Since $\mathcal W^\perp=\mathcal W_1^\perp\times\cdots
\times\mathcal W_r^\perp$, we may take $T_i(u)=\zero$
for every $i\notin J$.

Let $u,u'$ be independent uniform elements of $(\F_2^r)^J$.
We bound $\Pr[u\in E]^2=\Pr[u,u'\in E]$ by considering
whether the two witnesses agree.

\paragraph{Equal witnesses}
We show that
\[
 \Pr[u,u'\in E\text{ and }T(u)=T(u')]\le 2^{-r/2}.
\]
Fix $u\in E$ and choose $i\in J$ with $T_i(u)\ne\zero$.
Since $T_i(u)$ has rank $r$ and $B_i$ has minimum rank
in $B_i+\mathcal W_i^\perp$, we have
\[
 r=\rk T_i(u)
 \le \rk B_i+\rk(B_i+T_i(u))
 \le 2\rk(B_i+T_i(u)).
\]
It follows that $\rk(B_J+T_J(u))\ge r/2$.
Every $u'\in E$ with the same witness satisfies
$(B+T(u))^\top u'=\zero$, which holds with probability
\[
 2^{-\rk(B_J+T_J(u))}\le 2^{-r/2}.
\]
Averaging over $u$ proves the bound.

\paragraph{Distinct witnesses}
We show that
\[
 \Pr[u,u'\in E\text{ and }T(u)\ne T(u')]\le 2^{1-r}.
\]

The key observation is that for any $x,y,u,u'\in E$
satisfying $x+y=u+u'$, adding the four witness equations
eliminates $B$ and gives
\begin{equation}\label{eq:four-witnesses}
 T(x)^\top x+T(y)^\top y
 +T(u)^\top u+T(u')^\top u'=\zero.
\end{equation}
We claim that
\begin{equation}\label{eq:block-agreement}
 T_i(x)\ne T_i(y)
 \quad\Longrightarrow\quad
 u_i\in\{x_i,y_i\}
 \qquad\text{for every }i\in J.
\end{equation}

Indeed, expand each witness in terms of the generators.
The coefficient of each $M_{i,j}^\top$ in
\eqref{eq:four-witnesses} belongs to
\[
 \operatorname{span}\{x_i,y_i,u_i,u'_i\},
\]
which has dimension at most three since $x_i+y_i=u_i+u'_i$.
By \cref{lem:generators}, every such coefficient must vanish.

Now suppose $T_i(x)\ne T_i(y)$. By symmetry, some generator
appears in $T_i(x)$ but not in $T_i(y)$. Its coefficient
belongs to
\[
 \{x_i,x_i+u_i,x_i+u'_i,x_i+u_i+u'_i\}
 =\{x_i,x_i+u_i,y_i+u_i,y_i\}.
\]
Since this coefficient vanishes and $x_i,y_i\ne\zero$,
we obtain $u_i\in\{x_i,y_i\}$, proving
\eqref{eq:block-agreement}.

Now condition on $s\coloneqq u+u'$. If no pair $x,y\in E$
with $x+y=s$ has distinct witnesses, the conditional
probability in question is zero. Otherwise, fix such a pair
and a block $i\in J$ with $T_i(x)\ne T_i(y)$.
By \eqref{eq:block-agreement}, every pair $u,u'\in E$
with $u+u'=s$ satisfies $u_i\in\{x_i,y_i\}$.
Since $u_i$ remains uniform in $\F_2^r$ conditioned on $s$,
this occurs with probability at most $2^{1-r}$.

\paragraph{Conclusion}
Combining the two bounds gives
\[
 \Pr[u\in E]^2
 \le 2^{-r/2}+2^{1-r}
 \le 2^{1-r/2}.
\]
Consequently,
\begin{align*}
 0\le \E_{X\sim\mathcal D_J}\chi_B(X)
       -2^{-\rk B_J}
 &\le \Pr[u\in E]+\frac r{32}2^{-r}\\
 &\le 2^{1/2-r/4}+\frac r{32}2^{-r}
 \le 2^{-r/32}.\qedhere
\end{align*}
\end{proof}
 
\bibliographystyle{alpha}
\bibliography{citations}
\end{document}